\documentclass[aps,prl,twocolumn,superscriptaddress,floatfix,reprint,longbibliography]{revtex4-2}

\usepackage{amsmath,amssymb,amsfonts,bm,booktabs,graphicx,array,shuffle}

\usepackage{xcolor}
\usepackage[normalem]{ulem}
\usepackage{tikz}
\usetikzlibrary{arrows.meta,calc,positioning}
\definecolor{schubertBlue}{RGB}{24,78,138}
\definecolor{schubertTeal}{RGB}{15,118,110}
\definecolor{schubertRed}{RGB}{185,38,48}
\definecolor{schubertGold}{RGB}{178,112,16}
\definecolor{schubertSlate}{RGB}{71,85,105}
\usepackage[colorlinks=true,linkcolor=schubertBlue,citecolor=schubertBlue,urlcolor=schubertBlue]{hyperref}
\usepackage{CJK}
\newcommand{\cS}{\mathcal S}
\newcommand{\cA}{\mathcal A}
\newcommand{\QQ}{\mathbb Q}
\newcommand{\br}[1]{\langle #1\rangle}
\newcommand{\topic}[1]{\emph{#1.}\enspace}

\begin{document}
	
\begin{CJK*}{UTF8}{gbsn}
\title{All-Multiplicity Symbol Bootstrap in Planar \texorpdfstring{$\mathcal{N}{=}4$}{N=4} SYM at \texorpdfstring{$k+L=3$}{k+L=3}}

\author{Qu Cao (曹趣)}
\email{caoqu@westlake.edu.cn}
\author{Liang Zhang (张亮)}
\email{zhangliang@westlake.edu.cn}
\affiliation{Department of Physics, School of Science, Westlake University, Hangzhou 310030, China}
\affiliation{Institute of Natural Sciences, Westlake Institute for Advanced Study, Hangzhou 310024, China}

\date{\today}

\begin{abstract}
We formulate an all-multiplicity symbol bootstrap at $k+L=3$ in
planar $\mathcal{N}{=}4$ super Yang-Mills theory. A selection rule for
pairs of Schubert lines predicts the rational letters of two-loop NMHV
and three-loop MHV amplitudes. We impose physical first entries,
integrability, extended Steinmann relations, dihedral symmetry, and
smooth collinear limits. Together with spurious-pole cancellation for
NMHV and the MHV final-entry condition, these constraints uniquely
fix both symbols up to twelve points. We identify universal structural
patterns and perform nontrivial consistency checks.
\end{abstract}

\maketitle
\end{CJK*}

\section{Introduction}

Scattering amplitudes in planar $\mathcal{N}{=}4$ super Yang-Mills (SYM) theory
are constrained by dual superconformal symmetry, its Yangian extension,
and the amplitude/Wilson-loop duality~\cite{Alday:2007hr,Drummond:2008vq,Drummond:2009fd}.
The Bern-Dixon-Smirnov (BDS) ansatz~\cite{Bern:2005iz} absorbs the infrared
divergences and dual conformal anomaly, leaving finite, dual conformally
invariant (DCI) functions~\cite{Bern:2008ap}.
At $L$ loops, the polylogarithmic contributions have weight $2L$, and
their symbols make functional identities and sequential discontinuities
manifest~\cite{Goncharov:2010jf,Duhr:2011zq}.
We denote the multiplicity by $n$ and the helicity sector by
$\mathrm{N}^k\mathrm{MHV}$, with $k=0$ for MHV and $k=1$ for NMHV.
The $\bar Q$ equations~\cite{Caron-Huot:2011zgw,Caron-Huot:2011dec}
give the two-loop MHV symbol ($k+L=2$) for all $n$.
At $k+L=3$, they yield the two-loop NMHV symbols at eight and nine points,
their algebraic parts for all $n$~\cite{He:2019jee,HLZ}, and the three-loop
MHV symbol at eight points~\cite{MHV3Octagon}.
In this Letter, we use the bootstrap to study these $k+L=3$ amplitudes
at arbitrary multiplicity.

The symbol bootstrap~\cite{Dixon:2011pw,Dixon:2011nj,Caron-Huot:2020bkp}
starts from the most general integrable symbol over a given alphabet
and fixes its coefficients using first-entry conditions~\cite{Gaiotto:2011dt},
extended Steinmann relations~\cite{Steinmann,Caron-Huot:2019bsq},
symmetries, spurious-pole cancellation, and collinear
factorization~\cite{Bern:2004cz,Basso:2013vsa}.
At six and seven points, the finite $A_3$ and $E_6$ cluster algebras
provide the respective alphabets~\cite{Golden:2013xva}, while cluster
adjacency restricts consecutive entries~\cite{Drummond:2017ssj}.
The six-point symbols are known through nine
loops in the MHV sector~\cite{Caron-Huot:2019vjl,Dixon:2023kop,he_2026_22800071,Claude:2026cosmic9}, and seven loops in the  NMHV sector~\cite{Dixon:2026sjg}. At seven points,
both symbols are known through five loops~\cite{Heptagon3L,SteinmannHeptagon,Heptagon,FiveLoop}.

For $n\geq8$, a central challenge is to determine the symbol alphabet
\emph{a priori}. The $\mathrm{Gr}(4,n)$ cluster algebra is then infinite,
and algebraic letters from four-mass box cuts appear already at two
loops~\cite{He:2019jee,HLZ,MHV3Octagon}.
The boundaries of the amplituhedron~\cite{Arkani-Hamed:2013jha}
identify relevant cuts. Solving the associated Landau equations
yields candidate branch points~\cite{Dennen:2015Landau,Dennen:2016mdk,Prlina:2017azl,Prlina2018}.
Other approaches to predicting letters use
tropical geometry~\cite{Drummond:2019cxm,Arkani-Hamed:2019rds,Henke:2019hve,Drummond:2019qjk},
and plabic graphs~\cite{Mago:2020kmp}.
Schubert analysis~\cite{Yang:2022gko,He:2022TwistorGeometries,He:2023Schubert}
extracts candidate letters from the geometry of intersecting lines in
momentum-twistor space. Its Landau-based formulation reproduces the
two-loop MHV alphabet for all $n$~\cite{He:2024LandauSchubert}.

To predict the rational letters at $k+L=3$, we construct lines from
the edges of the momentum-twistor polygon and take the irreducible
factors of their pairwise incidence brackets $\br{\ell,m}$ as candidates.
Unrestricted pairings generate many extraneous letters. We therefore
propose a geometric \emph{selection rule} based on the cyclic order
of the edges met by the two lines, the edges they share, and the
choice of box-cut solution.

Our geometric construction predicts the rational letters at arbitrary
multiplicity. On the proposed alphabets, the bootstrap uniquely fixes
the two-loop NMHV and three-loop MHV symbols up to twelve points.
Every predicted letter occurs. We identify patterns in the positions
of the letters and test cluster adjacency~\cite{Drummond:2017ssj,AllLoop}
in the NMHV sector. Although we impose only smoothness in the
collinear limit~\cite{Heptagon3L,SteinmannHeptagon}, we recover the
full $(n-1)$-point symbols in BDS normalization. We also verify
triple-collinear factorization~\cite{Bern:2008ap,Badger:2015cxa}
and agreement with known results in $\mathbb R^{1,1}$
kinematics~\cite{Caron-Huot:2013vda}.

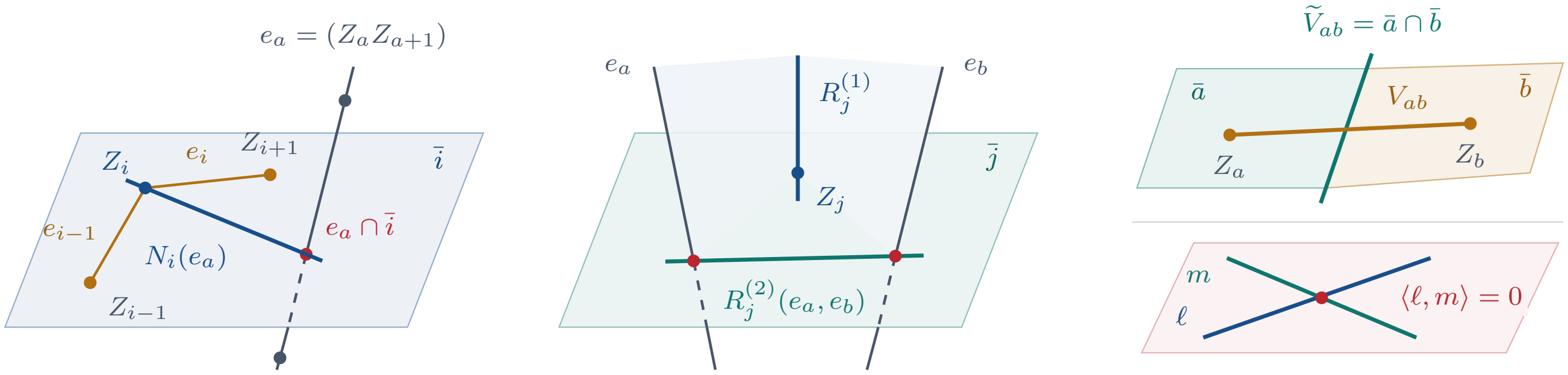
\begin{figure*}[t]
\centering
\resizebox{\textwidth}{!}{%
\begin{tikzpicture}[
    >=Latex,
    every node/.style={font=\footnotesize},
    pt/.style={circle,fill=#1,inner sep=1.35pt},
    pt/.default=black
]
\begin{scope}[shift={(0,0)}]
    \fill[schubertBlue!8] (0.0,0.45) -- (4.25,0.45) -- (5.05,2.50) -- (0.80,2.50) -- cycle;
    \draw[schubertBlue!45,thin] (0.0,0.45) -- (4.25,0.45) -- (5.05,2.50) -- (0.80,2.50) -- cycle;
    \node[schubertBlue!85!black] at (4.58,2.24) {$\bar{i}$};
    \coordinate (Zim) at (0.90,0.92);
    \coordinate (Zi)  at (1.48,1.92);
    \coordinate (Zip) at (2.80,2.06);
    \draw[schubertGold,thick] (Zim) -- (Zi) -- (Zip);
    \node[pt=schubertGold] at (Zim) {};
    \node[pt=schubertBlue] at (Zi)  {};
    \node[pt=schubertGold] at (Zip) {};
    \node[below right=1pt and 2pt,schubertSlate] at (Zim) {$Z_{i-1}$};
    \node[above left=1pt and 1pt,schubertBlue]   at (Zi)  {$Z_i$};
    \node[above=2pt,schubertSlate]               at (Zip) {$Z_{i+1}$};
    \node[left=3pt,schubertGold!85!black]  at ($(Zim)!0.52!(Zi)$) {$e_{i-1}$};
    \node[above=2.5pt,schubertGold!85!black] at ($(Zi)!0.42!(Zip)$) {$e_i$};
    \coordinate (EaTop)  at (3.68,3.20);
    \coordinate (P)      at (3.18,1.22);
    \coordinate (EaEdge) at (2.99,0.45);
    \coordinate (EaBot)  at (2.87,0.00);
    \draw[schubertSlate,thick,dashed] (P) -- (EaEdge);
    \draw[schubertSlate,thick] (EaEdge) -- (EaBot);
    \draw[schubertSlate,thick] (EaTop) -- (P);
    \node[pt=schubertSlate] at ($(EaTop)!0.18!(P)$) {};
    \node[pt=schubertSlate] at ($(EaEdge)!0.72!(EaBot)$) {};
    \node[above=2pt,schubertSlate] at (EaTop) {$e_a=(Z_a Z_{a+1})$};
    \node[pt=schubertRed] at (P) {};
    \node[above right=1.5pt and 2.5pt,schubertRed] at (P) {$e_a\cap\bar{i}$};
    \draw[schubertBlue,very thick] ($(Zi)!-0.12!(P)$) -- ($(P)!-0.10!(Zi)$);
    \node[below left=2pt and 0pt,schubertBlue] at ($(Zi)!0.58!(P)$) {$N_i(e_a)$};
    \node[font=\small] at (2.52,-0.48) {(a) Three-edge Schubert line $N_i(e_a)$};
\end{scope}
\begin{scope}[shift={(5.85,0)}]
    \fill[schubertTeal!8] (0.0,0.45) -- (4.25,0.45) -- (5.05,2.50) -- (0.80,2.50) -- cycle;
    \draw[schubertTeal!45,thin] (0.0,0.45) -- (4.25,0.45) -- (5.05,2.50) -- (0.80,2.50) -- cycle;
    \node[schubertTeal!85!black] at (4.58,2.24) {$\bar{j}$};
    \coordinate (Zj) at (2.52,2.08);
    \coordinate (EaTop)  at (1.00,3.20);
    \coordinate (Pa)     at (1.42,1.15);
    \coordinate (EaEdge) at (1.56,0.45);
    \coordinate (EaBot)  at (1.65,0.00);
    \coordinate (EbTop)  at (4.05,3.20);
    \coordinate (Pb)     at (3.55,1.20);
    \coordinate (EbEdge) at (3.37,0.45);
    \coordinate (EbBot)  at (3.25,0.00);
    \coordinate (R1Top) at (2.52,3.32);
    \fill[schubertBlue!7,opacity=0.85] (Zj) -- (R1Top) -- (EaTop) -- (Pa) -- cycle;
    \fill[schubertBlue!5,opacity=0.85] (Zj) -- (R1Top) -- (EbTop) -- (Pb) -- cycle;
    \draw[schubertSlate,thick,dashed] (Pa) -- (EaEdge);
    \draw[schubertSlate,thick] (EaEdge) -- (EaBot);
    \draw[schubertSlate,thick] (EaTop) -- (Pa);
    \node[left=3pt,schubertSlate] at (EaTop) {$e_a$};
    \draw[schubertSlate,thick,dashed] (Pb) -- (EbEdge);
    \draw[schubertSlate,thick] (EbEdge) -- (EbBot);
    \draw[schubertSlate,thick] (EbTop) -- (Pb);
    \node[right=3pt,schubertSlate] at (EbTop) {$e_b$};
    \draw[schubertTeal,very thick] ($(Pa)!-0.14!(Pb)$) -- ($(Pb)!-0.14!(Pa)$);
    \node[pt=schubertRed] at (Pa) {};
    \node[pt=schubertRed] at (Pb) {};
    \node[below=3pt,schubertTeal] at ($(Pa)!0.50!(Pb)$) {$R_j^{(2)}(e_a,e_b)$};
    \draw[schubertBlue,very thick] ($(Zj)!-0.24!(R1Top)$) -- (R1Top);
    \node[pt=schubertBlue] at (Zj) {};
    \node[below right=1pt and 2pt,schubertBlue] at (Zj) {$Z_j$};
    \node[right=3pt,schubertBlue] at ($(Zj)!0.68!(R1Top)$) {$R_j^{(1)}$};
    \node[font=\small] at (2.52,-0.48) {(b) Four-edge transversals $R_j^{(1)}, R_j^{(2)}$};
\end{scope}
\begin{scope}[shift={(11.75,0)}]
    \fill[schubertTeal!9] (0.20,1.92) -- (2.20,1.92) -- (2.62,3.18) -- (0.62,3.18) -- cycle;
    \draw[schubertTeal!50,thin] (0.20,1.92) -- (2.20,1.92) -- (2.62,3.18) -- (0.62,3.18) -- cycle;
    \fill[schubertGold!10] (2.20,1.92) -- (4.35,2.08) -- (4.70,3.24) -- (2.62,3.18) -- cycle;
    \draw[schubertGold!55,thin] (2.20,1.92) -- (4.35,2.08) -- (4.70,3.24) -- (2.62,3.18) -- cycle;
    \node[schubertTeal!85!black] at (0.85,2.94) {$\bar{a}$};
    \node[schubertGold!85!black] at (4.30,3.00) {$\bar{b}$};
    \draw[schubertTeal,very thick] (2.14,1.76) -- (2.68,3.34);
    \node[above=2pt,schubertTeal] at (2.68,3.34) {$\widetilde{V}_{ab}=\bar{a}\cap\bar{b}$};
    \coordinate (Za) at (1.18,2.48);
    \coordinate (Zb) at (3.72,2.60);
    \draw[schubertGold,very thick] (Za) -- (Zb);
    \node[pt=schubertGold] at (Za) {};
    \node[pt=schubertGold] at (Zb) {};
    \node[below=3pt,schubertSlate] at (Za) {$Z_a$};
    \node[below=3pt,schubertSlate] at (Zb) {$Z_b$};
    \node[above=2pt,schubertGold!85!black] at ($(Za)!0.74!(Zb)$) {$V_{ab}$};
    \draw[schubertSlate!25,thin] (0.15,1.56) -- (4.70,1.56);
    \fill[schubertRed!6] (0.25,0.18) -- (4.10,0.18) -- (4.65,1.34) -- (0.80,1.34) -- cycle;
    \draw[schubertRed!35,thin] (0.25,0.18) -- (4.10,0.18) -- (4.65,1.34) -- (0.80,1.34) -- cycle;
    \coordinate (Int) at (2.15,0.76);
    \draw[schubertBlue,very thick] (0.90,0.34) -- (3.30,1.18);
    \draw[schubertTeal,very thick] (1.15,1.18) -- (3.15,0.34);
    \node[pt=schubertRed] at (Int) {};
    \node[above left=0pt and 2pt,schubertBlue] at (0.92,0.36) {$\ell$};
    \node[below left=0pt and 2pt,schubertTeal] at (1.17,1.16) {$m$};
    \node[schubertRed,fill=schubertRed!6,inner sep=1.5pt] at (3.62,0.76) {$\br{\ell,m}=0$};
    \node[font=\small] at (2.45,-0.48) {(c) Degenerations \& bracket $\br{\ell,m}=0$};
\end{scope}
\end{tikzpicture}%
}
\caption{Lines in momentum-twistor space. (a) $N_i(e_a)$ joins $Z_i$
to $e_a\cap\bar i$. (b) Of the two transversals to $e_{j-1},e_j,e_a,e_b$,
$R_j^{(1)}$ passes through $Z_j$ and $R_j^{(2)}$ lies in $\bar j$.
(c) The parity-conjugate chords $V_{ab}$ and $\widetilde V_{ab}$
(top) and the incidence condition $\br{\ell,m}=0$ (bottom).}
\label{fig:schubert_lines}
\end{figure*}

\section{Unified \texorpdfstring{$k+L=3$}{k+L=3} symbol alphabet}

In momentum-twistor space~\cite{Hodges}, the dual coordinates $x_i$
correspond to lines $(Z_{i-1}Z_i)\subset\mathbb P^3$, with
$p_i=x_i-x_{i+1}$ and $x_{ij}=x_i-x_j$.
We write $e_i=(Z_i Z_{i+1})$ for the polygon edges,
$\bar i=(Z_{i-1}Z_iZ_{i+1})$ for the adjacent planes, and
$\br{ijkl}=\det(Z_i Z_j Z_k Z_l)$ for the four-brackets.
All labels are cyclic modulo $n$.

\topic{\uline{1. Rational letters}}\quad
A line meeting two adjacent edges $e_{i-1}$ and $e_i$ either passes
through their common vertex $Z_i$ or lies in their plane $\bar i$.
These two branches underlie our construction~\cite{Dennen:2016mdk,Prlina2018,He:2021eec,Yang:2022gko}
(Fig.~\ref{fig:schubert_lines}). Imposing both conditions and requiring
the line to meet a third edge $e_a$ gives
\begin{equation}
N_i(e_a)=Z_i\vee(e_a\cap\bar i)=\bar i\cap(i\,e_a),
\label{eq:nline}
\end{equation}
where $\vee$ joins two points and $(i\,e_a)$ denotes the plane
spanned by $Z_i$ and $e_a$. In particular, $N_i(e_{i+1})=e_i$.
For four distinct edges $e_{j-1},e_j,e_a,e_b$, each branch gives
one solution of the box quadruple cut~\cite{Prlina:2017azl},
\begin{align}
R_j^{(1)}(e_a,e_b)&=(j\,e_a)\cap(j\,e_b),\nonumber\\
R_j^{(2)}(e_a,e_b)&=(e_a\cap\bar j)\vee(e_b\cap\bar j).
\label{eq:lines}
\end{align}
When $e_{j-1},e_j$ are the only adjacent pair, $R_j^{(1)}$ and
$R_j^{(2)}$ solve the three-mass box cut. For the two-mass-easy
box, the remaining edges form a second adjacent pair $e_{a-1},e_a$.
The two solutions then reduce to the vertex chord $V_{ja}=(Z_j Z_a)$
and the dual chord $\widetilde V_{ja}=\bar j\cap\bar a$, respectively.
These expressions also cover the one-mass limit.
We identify coincident lines and remove common factors from their
Pl\"ucker coordinates.

Two lines $\ell=(XY)$ and $m=(UV)$ intersect precisely when their
incidence bracket
\begin{equation}
\kappa(\ell,m)=\br{\ell,m}=\br{XYUV}
\label{eq:incidence}
\end{equation}
vanishes. The same bracket appears in the mutual positivity
condition $\br{\ell,m}>0$ for oriented loop lines in the MHV
amplituhedron~\cite{Arkani-Hamed:2017vfh}. We take as candidate letters the distinct nonconstant
irreducible factors of the nonzero brackets, up to overall constants.

\begin{figure}[!htbp]
\centering
\begin{tikzpicture}
\foreach \s/\n/\panel in {0/10/a,3.7/8/b}{
  \begin{scope}[xshift=\s cm]
  \foreach \i in {1,...,\n}{
    \pgfmathsetmacro{\ang}{90-360*(\i-1)/\n}
    \coordinate (v\i) at (\ang:1.03);
    \node[schubertSlate] at (\ang:1.30) {\scriptsize $\i$};
  }
  \foreach \i in {1,...,\n}{
    \pgfmathtruncatemacro{\jnext}{mod(\i,\n)+1}
    \draw[schubertSlate!45,thin] (v\i)--(v\jnext);
  }
  \ifnum\n=10
    \draw[schubertBlue,line width=2pt] (v1)--(v2)--(v3) (v4)--(v5);
    \draw[schubertRed,line width=2pt] (v6)--(v7)--(v8) (v9)--(v10);
  \else
    \draw[schubertBlue,line width=2pt] (v8)--(v1)--(v2) (v3)--(v4);
    \draw[schubertRed,line width=2pt] (v4)--(v5)--(v6)--(v7)--(v8);
  \fi
  \foreach \i in {1,...,\n}{\fill[schubertSlate] (v\i) circle (1.25pt);}
  \node at (0,0) {\footnotesize (\panel)};
  \end{scope}
}
\end{tikzpicture}
\caption{Disjoint planar supports. (a) $N_2(e_4)$ (blue) and
$N_7(e_9)$ (red) involve ten twistors. (b) $N_1(e_3)$ (blue) pairs
with $V_{57}$ in two-loop NMHV. Its parity partner $\widetilde V_{57}$
has the same support (red) and enters at three loops in MHV.}
\label{fig:support}
\end{figure}
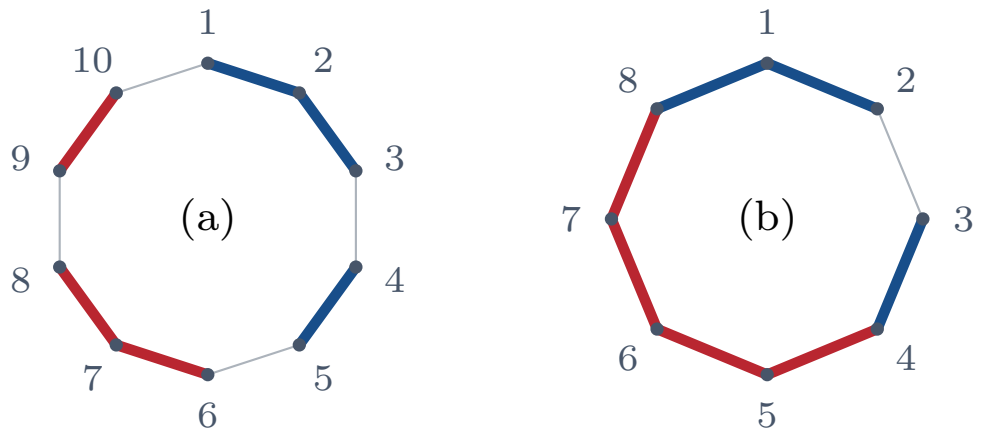

\emph{Two-loop NMHV.} Unrestricted pairings yield many letters
absent from the two-loop NMHV symbol. To select the relevant pairs,
we define the \emph{support} $S(\ell)$ as the set of polygon edges
that $\ell$ meets identically. For example,
$S(N_i(e_a))=\{e_{i-1},e_i,e_a\}$. We call two supports planar if
one lies in a closed cyclic arc between consecutive edges of the
other (Fig.~\ref{fig:support}).

We include external edges among the $N$ lines and both types of
chords among the $R$ lines. We exclude $RR$ pairs and propose the
following \emph{selection rule} for planar $NN$ and $NR$ pairs.
It distinguishes a vertex chord from its dual despite their
identical supports.
\begin{enumerate}
\item Retain every $NN$ pair.
\item Retain an $NR$ pair whenever $N$ is an external edge or $R$
is a vertex chord.
\item For all other $NR$ pairs, require a shared edge. Exclude the
case in which the only shared edge is the isolated edge $e_a$ of
$N_i(e_a)$ and belongs to the unique adjacent pair in a three-mass
support $S(R)$.
\end{enumerate}
For example, at nine points both $R_4^{(s)}(e_6,e_8)$ and
$R_6^{(s)}(e_3,e_8)$ form planar pairs with $N_1(e_3)$ and share
only $e_3$ with it ($s=1,2$). The third rule excludes the first pairing
and retains the second, since $e_3$ belongs to the adjacent pair
$\{e_3,e_4\}$ in the first case and is isolated in the second.

Let $\mathcal P_n$ denote the retained pairs and $\operatorname{Prim}$
the factorization prescription above. Our prediction is
\begin{equation}
\cA_{n,{\rm NMHV}}^{(2),{\rm rat}}
=\operatorname{Prim}\{\kappa(\ell,m):(\ell,m)\in\mathcal P_n\}.
\label{eq:nmhv2_alphabet}
\end{equation}
Each generator involves at most ten twistors, a bound saturated by
$\kappa(N_2(e_4),N_7(e_9))$ in Fig.~\ref{fig:support}(a).
The alphabet contains all rational norm factors of Ref.~\cite{HLZ}.
Explicit generators for all $n\geq8$ are given in Appendix~\ref{app:alphabets}.

\emph{Three-loop MHV.} We propose two additional families of rational
letters,
\begin{equation}
\cA_{n,{\rm MHV}}^{(3),{\rm rat}}=\cA_{n,{\rm NMHV}}^{(2),{\rm rat}}
\sqcup\cA_n^{\rm par}\sqcup\cA_n^{\rm mix}.
\label{eq:mhv3_alphabet}
\end{equation}
The first family, $\cA_n^{\rm par}$, completes the NMHV alphabet
under parity. The second, $\cA_n^{\rm mix}$, arises from incidences
between a vertex chord and a dual chord.

Exchanging $Z_i$ and $\bar i$ interchanges the two branches in
Fig.~\ref{fig:schubert_lines}. Thus parity preserves the $N$ lines
and exchanges $R^{(1)}\leftrightarrow R^{(2)}$ and
$V\leftrightarrow\widetilde V$.

Consider the eight-point example in Fig.~\ref{fig:support}(b).
The chords $V_{57}$ and $\widetilde V_{57}$ have identical support
$\{e_4,e_5,e_6,e_7\}$, disjoint from
$S(N_1(e_3))=\{e_8,e_1,e_3\}$. The NMHV rule thus retains only the
vertex chord in this pairing. Its parity conjugate supplies a new
cubic letter (Eq.~\eqref{eq:parity_pair}).
In general, $\cA_n^{\rm par}$ consists
of the cubic letters from $\kappa(N_a(e_b),\widetilde V_{cd})$ with
nonexternal $N$ and disjoint planar supports. Each involves at most
eleven twistors.

To construct $\cA_n^{\rm mix}$, consider a cyclic quartet
$\rho=(a,b,c,d)$ with all four gaps at least two. The two planar
pairings are $ab\mid cd$ and $ad\mid bc$.
Either pair can label the dual chord, giving four quadratic letters
per quartet, each involving at most eight twistors.

There are $N_{4\rm m}=\tfrac n4\binom{n-5}{3}$ such quartets, one per
four-mass box. The parity and mixed families contribute $8N_{4\rm m}$
and $4N_{4\rm m}$ letters, respectively (Appendix~\ref{app:alphabets}).
At eight points the two families add $16+8$ letters to the $180$
NMHV letters, reproducing the $204$ rational letters of the three-loop
MHV octagon~\cite{MHV3Octagon}.

\topic{\uline{2. Algebraic letters}}\quad
The $\bar Q$ equations give the four-mass algebraic alphabet of
two-loop NMHV amplitudes for all $n$~\cite{He:2019jee,HLZ}.
Following the conjecture of Li and Zhang~\cite{MHV3Octagon}, we use
the same algebraic alphabet for three-loop MHV amplitudes.
For each four-mass box $\rho$, we write its cross-ratios as
$u_\rho=z_\rho\bar z_\rho$ and $v_\rho=(1-z_\rho)(1-\bar z_\rho)$.
Changing the sign of $\sqrt{\Delta_\rho}=z_\rho-\bar z_\rho$
exchanges $z_\rho$ and $\bar z_\rho$. We choose letters $\alpha_{\rho a}$
that invert under this exchange, so their logarithmic differentials
are Galois-odd.

Each box supplies nine basic letters and two additional endpoint
letters for each corner with at least three particles~\cite{HLZ,Mago:2020kmp,Yang:2022gko}.
A box with $m_\rho$ two-particle corners thus contributes
$9+2(4-m_\rho)=17-2m_\rho$ independent letters. The full set of $17$
first occurs at $n=12$, when all four gaps can equal three.

\begin{table}[!htbp]
\caption{Symbol alphabets in homogeneous coordinates. Both sectors
share the four-mass roots and algebraic letters. }
\label{tab:alphabet}
\begin{ruledtabular}
\begin{tabular}{r r r rr rr}
 & & & \multicolumn{2}{c}{2L NMHV} & \multicolumn{2}{c}{3L MHV} \\
\cline{4-5}\cline{6-7}
$n$ & $N_{4\rm m}$ & Alg. & Rat. & Total & Rat. & Total \\
\hline
8  &   2 &   18 &  180 &  198 &  204 &  222 \\
9  &   9 &   99 &  531 &  630 &  639 &  738 \\
10 &  25 &  305 & 1265 & 1570 & 1565 & 1870 \\
11 &  55 &  715 & 2585 & 3300 & 3245 & 3960 \\
12 & 105 & 1425 & 4734 & 6159 & 5994 & 7419
\end{tabular}
\end{ruledtabular}
\end{table}

\section{Symbol bootstrap}

Using the alphabets of Table~\ref{tab:alphabet}, we bootstrap
$\cS(E_{n,k}^{(L)})$ in BDS-like normalization~\cite{Alday:2009dv,Yang:2010as}
for $4\nmid n$ and $\cS(R_{n,k}^{(L)})$ in BDS normalization for
$4\mid n$ (Appendix~\ref{app:normalizations}).
We supplement five common conditions with spurious-pole cancellation
for NMHV and the final-entry condition for MHV.

(i)~\emph{Physical first entries.} The first entry lies in the
$n(n-5)/2$-dimensional space $W_1$ of DCI combinations of physical
channel logarithms~\cite{Gaiotto:2011dt}.

(ii)~\emph{Integrability.} For any two adjacent entries, let $c_{ab}$
denote the coefficient of $a\otimes b$ with all other entries fixed.
We require $\sum_{a,b}c_{ab}\,d\log a\wedge d\log b=0$.
The wedge of two Galois-odd one-forms associated with the same root
is rational, coupling the rational and algebraic sectors.

(iii)~\emph{Extended Steinmann (ES) relations.} Consecutive
discontinuities in overlapping multiparticle channels $I,J$ must
vanish at every pair of adjacent symbol entries. For algebraic
letters we take the two discontinuities on compatible sheets.
For $4\nmid n$ we impose ES directly on the BDS-like symbol.
For $4\mid n$ we first convert to minimal
normalization~\cite{Caron-Huot:2019bsq,Sklyanin}. The known
lower-loop shift $K_{n,k}^{(L)}$ then makes the constraint on the
BDS symbol inhomogeneous (Eq.~\eqref{eq:affine}).

(iv)~\emph{Dihedral symmetry.} The full symbol is invariant under
$D_n$, which acts simultaneously on the five-brackets and their
coefficient symbols in the NMHV sector.

(v)~\emph{Smooth collinear limit.} We impose smoothness in BDS
normalization. As $p_i\to zP$ and $p_{i+1}\to(1-z)P$, each
surviving coefficient symbol must depend only on $(n-1)$-point
kinematics. All dependence on the regulator, $z$, and the approach
parameters must cancel in every entry~\cite{Heptagon3L,SteinmannHeptagon}.
We do not supply the $(n-1)$-point symbol as boundary data.

\topic{\uline{1. Two-loop NMHV bootstrap}}\quad
We expand the symbol in a basis of $\binom{n-1}{4}$ independent
five-brackets~\cite{Mason:2009qx},
\begin{equation}
\cS_n^{\rm NMHV}=\sum_I Y_I\,\cS(F_I),\qquad Y_I=[1abcd].
\label{eq:nmhv_ansatz}
\end{equation}
Let $W_4$ consist of the integrable weight-four symbols over the
NMHV alphabet that begin in $W_1$ and satisfy homogeneous ES.
For $4\nmid n$, each $\cS(F_I)$ lies in $W_4$. For $4\mid n$,
each coefficient is the sum of a particular solution of
the inhomogeneous ES equations and an arbitrary element of $W_4$.
In either case we start with $\binom{n-1}{4}\dim W_4$ free parameters.

Locality requires the residues to cancel on every spurious
four-bracket divisor $\Sigma$~\cite{Hodges},
\begin{equation}
\sum_I r_{\Sigma,I}\,\cS(F_I)\big|_\Sigma=0,
\label{eq:spurious}
\end{equation}
where $r_{\Sigma,I}$ is the residue of $Y_I$ on $\Sigma$.
In restricting the symbols to $\Sigma$, we retain the leading
dependence on the normal coordinate as well as the tangential
kinematics.

Since $R_{n,1}^{\rm tree}$ has no spurious poles, every variation
$R_{n,1}^{\rm tree}\,\cS(F)$ with $\cS(F)\in W_4$ satisfies
Eq.~\eqref{eq:spurious}. These variations form the tree subspace.
At twelve points, spurious-pole cancellation reduces $33\,010\,230$
parameters to $100\,031$ in the tree subspace and just $34$ modulo
it. Dihedral symmetry reduces these counts to $4330$ and $3$,
respectively (Table~\ref{tab:bootstrap_params}).
Smoothness in a single $k$-preserving collinear channel fixes all
remaining parameters, including those in the tree subspace.

\topic{\uline{2. Three-loop MHV bootstrap}}\quad
We require the final entry to lie in the $n(n-5)$-dimensional space
spanned by logarithms of the projectively invariant ratios
$\br{\bar i\,j}\br{\bar k\,l}/(\br{\bar i\,l}\br{\bar k\,j})$~\cite{Caron-Huot:2011zgw,Caron-Huot:2011dec,MHV3Octagon}.

We construct the weight-six space by $4\vert 2$ sewing. Let
$\mathcal L_{n,4}$ and $\mathcal R_{n,2}$ denote the integrable
symbol spaces over the MHV alphabet of weight four with physical
first entries and weight two with MHV final entries, respectively.
In their tensor product, only integrability across entries four
and five remains to be imposed. Denoting the corresponding wedge
map by $\mathcal I_{4,5}$, we obtain
\begin{equation}
\mathcal W_{n,6}=\ker\!\left(
\mathcal I_{4,5}\big|_{\mathcal L_{n,4}\otimes\mathcal R_{n,2}}
\right).
\label{eq:sewing}
\end{equation}
Before imposing dihedral symmetry, ES, or collinear smoothness,
this space has dimension just three at $n=9,10,11$ and eleven
at $n=12$ (Table~\ref{tab:bootstrap_params}).

\begin{table}[!htbp]
\caption{Dimensions at successive stages of the bootstrap.
For inhomogeneous constraints we count the remaining free parameters.
Each indented row gives the dimension at the preceding stage
modulo the tree subspace. We include the nine-point NMHV bootstrap
as a check against the known symbol~\cite{HLZ}.}
\label{tab:bootstrap_params}
\begin{ruledtabular}
\setlength{\tabcolsep}{3pt}
\begin{tabular}{@{}lrrrr@{}}
Space / Stage & $9$ & $10$ & $11$ & $12$ \\
\hline
\multicolumn{5}{l}{\emph{Two-loop NMHV ($w=4$)}} \\
Scalar $W_4$ & 6108 & 17555 & 44033 & 100031 \\
With five-brackets & 427560 & 2211930 & 9246930 & 33010230 \\
$+$ no spurious poles & 6118 & 17566 & 44045 & 100065 \\
\quad Modulo tree & 10 & 11 & 12 & 34 \\
$+$ $D_n$ symmetry & 370 & 948 & 2089 & 4333 \\
\quad Modulo tree & 2 & 2 & 2 & 3 \\
$+$ smooth collinear & \textbf{0} & \textbf{0} & \textbf{0} & \textbf{0} \\
\hline
\multicolumn{5}{l}{\emph{Three-loop MHV ($w=6$)}} \\
Left $\mathcal L_{n,4}$ ($w=4$) & 37356 & 121650 & 332948 & 804293 \\
Right $\mathcal R_{n,2}$ ($w=2$) & 846 & 1625 & 2827 & 4578 \\
$+$ $4\vert 2$ sewing & 3 & 3 & 3 & 11 \\
$+$ $D_n$ symmetry & 3 & 3 & 3 & 4 \\
$+$ ES & 1 & 1 & 1 & 2 \\
$+$ smooth collinear & \textbf{0} & \textbf{0} & \textbf{0} & \textbf{0}
\end{tabular}
\end{ruledtabular}
\end{table}

The jump from three to eleven comes entirely from products of
lower-weight functions. At $n=9,10,11$ the three-loop remainder
is accompanied by $H_n^3$ and $H_n R_{n,0}^{(2)}$, where $H_n$ is
the one-loop BDS-like MHV amplitude. At $n=12$ two independent
DCI logarithms of ratios of two-particle invariants give ten
products. Their seven sextic monomials contribute directly, while
their three quadratic monomials multiply the two-loop remainder
(Appendix~\ref{app:constraints}).

At $n=9,10,11$ all three symbols are dihedral singlets, and ES
leaves one overall coefficient. At $n=12$ dihedral symmetry
leaves four parameters and the inhomogeneous ES equations leave
two. In both cases collinear smoothness in BDS normalization
fixes all remaining parameters.

\section{Analytic structure and consistency checks}

\topic{\uline{1. Entry patterns}}\quad
Let $\mathsf E$ and $\mathsf O$ denote rational and Galois-odd
algebraic letters, respectively. Up to twelve points the symbol
words fall into four classes,
\[
\begin{aligned}
\text{Two-loop NMHV}\quad &\mathsf{EEEE},\quad \mathsf{EOOE},\\
\text{Three-loop MHV}\quad &\mathsf{EEEEEE},\quad \mathsf{EOOEEE}.
\end{aligned}
\]
In both sectors the odd letters occur in pairs associated with a
single four-mass root $\sqrt{\Delta_\rho}$. The algebraic part
always begins with the three-entry combination
\begin{equation}
B_\rho\otimes\alpha_{\rho a},\qquad
B_\rho=v_\rho\otimes\frac{z_\rho}{\bar z_\rho}
-u_\rho\otimes\frac{1-z_\rho}{1-\bar z_\rho}.
\label{eq:boxprefix}
\end{equation}
The $\bar Q$ equations give this four-mass box prefix for two-loop
NMHV at all $n$~\cite{He:2019jee,HLZ}. For three-loop MHV, the
pattern first observed in the octagon~\cite{MHV3Octagon} persists
up to twelve points.

The two families of rational letters added in
Eq.~\eqref{eq:mhv3_alphabet} occupy distinct positions.
Letters in $\cA_n^{\rm par}$ occur only in the fourth entry of
$\mathsf{EEEEEE}$ words, while those in $\cA_n^{\rm mix}$ occur
in the fifth entry.

\topic{\uline{2. Adjacency of two-loop NMHV amplitudes}}\quad
As for ES, we use BDS-like normalization for $4\nmid n$ and
minimal normalization for $4\mid n$.
We test adjacency of rational letters in homogeneous Pl\"ucker
coordinates using the Sklyanin bracket~\cite{Drummond:2017ssj,Sklyanin}
(Appendix~\ref{app:adjacency}).

\emph{Adjacent symbol letters.} Among consecutive rational letters,
precisely $N_{4\rm m}$ distinct unordered pairs fail this test, one
for each four-mass box. They occur only in entries two and three
and correspond to the two crossing channels of the box. In the
full symbol, the algebraic terms with prefix~\eqref{eq:boxprefix}
cancel the corresponding double discontinuities of the rational
part, as required by ES~\cite{AllLoop}.

\emph{Final entries and $R$-invariants.} We also find that each
final letter can be paired with $R$-invariants whose five poles
are all adjacent to it~\cite{Drummond:2009fd,Drummond:2018dfd,Mago:2019waa,Gurdogan:2020tip,OneLoop}.
Allowing all $\binom n5$ five-brackets modulo six-term identities
resolves every apparent violation in a fixed basis, including
those for prefixes with algebraic letters.

In BDS normalization, precisely the $n(n-5)$ nonfrozen final
letters $\br{\bar i\,j}$ fail this test for $9\le n\le12$.
The obstructions disappear upon conversion to BDS-like
normalization at nine through eleven points and to minimal
normalization at twelve points (Appendix~\ref{app:adjacency}).

\topic{\uline{3. Kinematic consistency checks}}\quad
The bootstrap requires a smooth collinear limit but leaves its
value unspecified. In every adjacent $k$-preserving
limit~\cite{Bern:2004cz}, we recover the full $(n-1)$-point symbol
in BDS normalization,
\begin{equation}
\lim_{p_i\parallel p_{i+1}}\cS(R_{n,k}^{(L)})
=\cS(R_{n-1,k}^{(L)}).
\label{eq:collinear_check}
\end{equation}
The NMHV limit includes terms from four-mass boxes whose algebraic
letters degenerate or rationalize. Our two-loop NMHV symbol at
nine points agrees with Ref.~\cite{HLZ}. The collinear limits of
the two nine-point symbols reproduce the known two-loop NMHV
and three-loop MHV octagons~\cite{He:2019jee,MHV3Octagon}.
A further collinear limit in the MHV sector gives the known
heptagon~\cite{Heptagon3L}.

In the triple-collinear limit, the three-loop MHV symbol splits
into the $(n-2)$-point and six-point remainder symbols. For two-loop
NMHV we recover both helicity assignments in the factorization
sum~\cite{Catani:2003vu,Badger:2015cxa}. Restricting our
four-dimensional symbols to $\mathbb R^{1,1}$, we recover the
known octagon symbols and the terms predicted by collinear
uplifting at ten and twelve points~\cite{Caron-Huot:2013vda,He:ReducedOctagons}.
Equations~\eqref{eq:2dresults} and~\eqref{eq:2dtail} display the
common structure of these limits.

\section{Conclusion and outlook}

We have bootstrapped the two-loop NMHV and three-loop MHV symbols
in planar $\mathcal{N}{=}4$ SYM up to twelve points. In each sector
the solution is unique on the proposed alphabet and contains every
predicted letter. In both sectors the algebraic terms begin with
a four-mass box symbol. For NMHV we also verify final-entry $R$-invariant
adjacency, using minimal normalization at twelve points.
With smoothness as our only collinear input, we recover the complete
$(n-1)$-point symbols.

Our geometric selection rule for pairs of lines in momentum-twistor
space yields rational letters involving at most ten twistors for
two-loop NMHV and eleven for three-loop MHV. The full set of $17$
independent algebraic letters associated with a single four-mass
root first occurs at $n=12$. We conjecture that for every
$n\geq8$ our construction gives the complete rational alphabet in
each sector and that the same bootstrap conditions uniquely determine
the corresponding symbol.

The all-$n$ results for two-loop MHV amplitudes~\cite{Caron-Huot:2011zgw,MHVAlln}
motivate an analytic approach to these conjectures at $k+L=3$.
It would be particularly interesting to derive the selection rule
from first principles and to prove that the symbols of the three-loop
MHV remainder and the lower-weight products identified here span
$\mathcal W_{n,6}$ for all $n\geq8$.
A further goal is to lift the symbols to functions~\cite{Duhr:2011zq}.
At $k+L=4$, can the symbol bootstrap still work for two-loop $\mathrm{N}^2\mathrm{MHV}$, three-loop NMHV,
and four-loop MHV amplitudes~\cite{Cao:2026N2MHV,Cao:2026octagon}?

\textbf{Acknowledgments.} We thank Song He, Xuhang Jiang, Jiahao Liu, Marcus Spradlin, Yichao Tang, and Anastasia Volovich for helpful discussions and fruitful collaborations on related projects. GPT-6 Astra assisted with calculations, checks, and manuscript preparation. The authors take full responsibility for the scientific content. Q.C is supported by the Westlake Fellows Program at Westlake University.

\textbf{Data availability.}
The two-loop NMHV and three-loop MHV symbols for $9\leq n\leq12$
are available on Zenodo~\cite{CaoZhang:KPlusL3Symbols}.

\bibliography{references}

\clearpage
\onecolumngrid
\phantomsection
\label{sm:start}
\begin{center}
{\large\bfseries Supplemental Material\par}
\medskip
{\bfseries All-Multiplicity Symbol Bootstrap in Planar
$\mathcal{N}{=}4$ SYM at $k+L=3$\par}
\medskip
Qu Cao and Liang Zhang
\end{center}

\appendix
\setcounter{secnumdepth}{2}
\numberwithin{equation}{section}
\numberwithin{table}{section}
\renewcommand{\theHequation}{App.\thesection.\arabic{equation}}
\renewcommand{\theHtable}{App.\thesection.\arabic{table}}

\section{Finite normalizations and symbol conventions}
\label{app:normalizations}

Let $A_{n,k}$ denote the color-ordered $n$-point $\mathrm{N}^k\mathrm{MHV}$
superamplitude with outgoing massless momenta. We work at generic complex
kinematics without choosing a real signature or a physical sheet.
We expand in $g^2=g_{\rm YM}^2 N_c/(16\pi^2)$, with
$\Gamma_{\rm cusp}(g^2)=4g^2-8\zeta_2 g^4+\mathcal O(g^6)$.
The BDS~\cite{Bern:2005iz}, BDS-like~\cite{Alday:2009dv,Yang:2010as},
and minimal~\cite{Caron-Huot:2019bsq,Sklyanin} normalizations define
the finite amplitudes
\begin{align}
R_{n,k}&=\frac{A_{n,k}}{A_n^{\rm BDS}}
=\sum_{L=0}^{\infty} g^{2L} R_{n,k}^{(L)},\nonumber\\
E_{n,k}&=\frac{A_{n,k}}{A_n^{\rm BDS\text{-}like}}
=R_{n,k}\exp\!\left[\frac{\Gamma_{\rm cusp}(g^2)}{4}H_n\right]
\qquad (4\nmid n),\nonumber\\
E_{n,k}^{\rm min}&=\frac{A_{n,k}}{A_n^{\rm min}}
=R_{n,k}\exp\!\left[\frac{\Gamma_{\rm cusp}(g^2)}{4}H_n^{\rm min}\right].
\label{eq:amp_defs}
\end{align}
Here $H_n=E_{n,0}^{(1)}$ and $H_n^{\rm min}=E_{n,0}^{(1),{\rm min}}$
are the corresponding one-loop MHV shifts. We have $R_{n,0}^{(0)}=1$,
$R_{n,0}^{(1)}=0$, and $R_{n,1}^{(0)}=R_{n,1}^{\rm tree}$.
At two and three loops, $R_{n,0}^{(L)}$ coincides with the $L$-loop
MHV remainder function.

For a weight-$w$ generalized polylogarithm $F$, the differential
$dF=\sum_\alpha F_\alpha\,d\log\phi_\alpha$ defines its symbol
recursively by $\cS(F)=\sum_\alpha \cS(F_\alpha)\otimes\phi_\alpha$~\cite{Goncharov:2010jf,Duhr:2011zq}.
The letters encountered in this recursion form the symbol alphabet. The symbol map
discards zeta-valued constants and maps products to shuffle products,
denoted by $\shuffle$. We write $S^{\shuffle m}$ for the $m$-fold
shuffle power of $S$. Expanding Eq.~\eqref{eq:amp_defs} for $4\nmid n$ gives
\begin{align}
\cS(E_{n,1}^{(2)})&=\cS(R_{n,1}^{(2)})
+\cS(H_n)\shuffle\cS(R_{n,1}^{(1)})
+\tfrac12\cS(H_n)^{\shuffle 2}R_{n,1}^{\rm tree},\nonumber\\
\cS(E_{n,0}^{(3)})&=\cS(R_{n,0}^{(3)})
+\cS(H_n)\shuffle\cS(R_{n,0}^{(2)})
+\tfrac16\cS(H_n)^{\shuffle 3}.
\label{eq:norm}
\end{align}
For $4\nmid n$, we bootstrap $\cS(E_{n,k}^{(L)})$ directly and
subtract the lower-loop terms in Eq.~\eqref{eq:norm} to take the
collinear limit in BDS normalization. For $4\mid n$, we bootstrap
$\cS(R_{n,k}^{(L)})$ directly. Replacing $H_n$ by $H_n^{\rm min}$
in the lower-loop terms of Eq.~\eqref{eq:norm} defines the known
shift $K_{n,k}^{(L)}$. We impose ES and test adjacency on the
minimally normalized symbol
$\cS(E_{n,k}^{(L),{\rm min}})=\cS(R_{n,k}^{(L)})+K_{n,k}^{(L)}$.

For two-loop NMHV amplitudes, the six-term identities~\cite{Mason:2009qx}
allow us to choose the $\binom{n-1}{4}$ independent five-brackets
$Y_I=[1abcd]$ with $2\le a<b<c<d\le n$ as a basis.
We write $\cS(E_{n,1}^{(2)})=\sum_I Y_I\,\cS(F_I)$ for $4\nmid n$
and similarly expand $\cS(R_{n,1}^{(2)})$ for $4\mid n$.
The coefficient symbols transform covariantly under $D_n$.

\section{Explicit all-multiplicity four-bracket alphabet}
\label{app:alphabets}

\topic{Rational letters}
Every rational letter in $\cA_{n,{\rm NMHV}}^{(2),{\rm rat}}$ and $\cA_{n,{\rm MHV}}^{(3),{\rm rat}}$ is a homogeneous Pl\"ucker polynomial of degree $1$, $2$, or $3$, expressed through five four-bracket structures (with cyclic labels modulo $n$, boundary edges $e_a=(a\,a{+}1)$, and adjacent planes $\bar i=(i{-}1\,i\,i{+}1)$):
\begin{align}
\text{Degree 1:}\quad & \br{abcd},\nonumber\\
\text{Degree 2:}\quad & \br{a(bc)(de)(fg)}=\br{abde}\br{acfg}-\br{abfg}\br{acde},\nonumber\\
 & \br{ab\,(cde)\cap(fgh)}=\br{abde}\br{cfgh}+\br{abec}\br{dfgh}+\br{abcd}\br{efgh},\nonumber\\
\text{Degree 3:}\quad & \br{A\cap B\cap C\cap D}=\det(W_A,W_B,W_C,W_D)\quad (W_{abc}\cdot Z=\br{abcZ}),\nonumber\\
 & \br{\bar j\,(a\,a{+}1)(b\,b{+}1)(c\,c{+}1)}=\br{c\,c{+}1\,(a\,a{+}1\cap\bar j)\,(b\,b{+}1\cap\bar j)}\nonumber\\
 &\qquad=\br{a{+}1\,\bar j}\br{b{+}1\,\bar j}\br{c\,c{+}1\,ab}-\br{a{+}1\,\bar j}\br{b\,\bar j}\br{c\,c{+}1\,a\,b{+}1}\nonumber\\
 &\qquad\quad-\br{a\,\bar j}\br{b{+}1\,\bar j}\br{c\,c{+}1\,a{+}1\,b}+\br{a\,\bar j}\br{b\,\bar j}\br{c\,c{+}1\,a{+}1\,b{+}1}.
\label{eq:fourbracket_defs}
\end{align}
For two adjacent planes $\bar c$ and $\bar d$, the second quadratic bracket simplifies to $\br{ab\,\bar c\cap\bar d}=\br{a\,\bar c}\br{b\,\bar d}-\br{a\,\bar d}\br{b\,\bar c}$, while $\br{\bar j\,e_a e_b e_c}=0$ expresses the collinearity of $e_a\cap\bar j, e_b\cap\bar j, e_c\cap\bar j\in\bar j$ (symmetric in $\{e_a,e_b,e_c\}$).

\topic{Examples of incidence brackets}
Pairing two external edges gives the four-bracket
$\kappa(e_i,e_j)=\br{i\,i{+}1\,j\,j{+}1}$, while pairing $N_1(e_3)$
with $e_5$ gives the quadratic letter
\begin{align}
\kappa\bigl(N_1(e_3),e_5\bigr)&=\br{1(2n)(34)(56)}\nonumber\\
&=\br{1234}\br{1n56}-\br{1256}\br{1n34}.
\label{eq:inc_ex}
\end{align}

For the eight-point example in Fig.~\ref{fig:support}(b), the two
incidence brackets are, up to sign,
\begin{align}
\kappa(N_1(e_3),V_{57})&=\br{1(28)(34)(57)},\nonumber\\
\kappa(N_1(e_3),\widetilde V_{57})
&=\br{\bar 1\cap(134)\cap\bar 5\cap\bar 7}.
\label{eq:parity_pair}
\end{align}
These are representatives of classes \textbf{Q2} and \textbf{C3} in
Table~\ref{tab:master_4br}, respectively. A representative of the
mixed family \textbf{Q6} is
\begin{equation}
\kappa(V_{13},\widetilde V_{57})
=\br{1456}\br{3678}-\br{1678}\br{3456}.
\label{eq:mixed_chord}
\end{equation}

\topic{Algebraic letters}
Each four-mass quartet $\rho=(a_0,a_1,a_2,a_3)=(a,b,c,d)$ defines
two cross-ratios,
\begin{align}
u_\rho&=\frac{x_{ab}^2 x_{cd}^2}{x_{ac}^2 x_{bd}^2}
=z_\rho\bar z_\rho,\nonumber\\
v_\rho&=\frac{x_{ad}^2 x_{bc}^2}{x_{ac}^2 x_{bd}^2}
=(1-z_\rho)(1-\bar z_\rho).
\label{eq:four_mass_uv}
\end{align}
Here $z_\rho-\bar z_\rho=\sqrt{\Delta_\rho}$ and
$\Delta_\rho=(1-u_\rho-v_\rho)^2-4u_\rho v_\rho$.
With $\chi_\rho(\gamma)=(z_\rho-\gamma)/(\bar z_\rho-\gamma)$,
the nine basic Galois-odd letters~\cite{He:2019jee,HLZ} are
\begin{equation}
\frac{z_\rho(1-\bar z_\rho)}{\bar z_\rho(1-z_\rho)},\qquad
\mathcal{C}_\rho^r\bigl[\chi_\rho(\gamma_{\rho,1})\bigr],\qquad
\mathcal{C}_\rho^r\bigl[\chi_\rho(\gamma_{\rho,2})\bigr]\qquad (r=0,1,2,3),
\label{eq:alg_basic}
\end{equation}
where the cyclic shift $\mathcal{C}_\rho:(a,b,c,d)\mapsto(b,c,d,a)$ sends $(z_\rho,\bar z_\rho)\mapsto(1-\bar z_\rho,1-z_\rho)$ and
\begin{equation}
\gamma_{\rho,1}=\frac{\br{c{-}1\,c\,d{-}1\,d}\br{a{-}1\,a\,b{-}1\,c}}{\br{b{-}1\,c\,d{-}1\,d}\br{a{-}1\,a\,c{-}1\,c}},\qquad
\gamma_{\rho,2}=\frac{\br{c{-}1\,c\,d{-}1\,d}\br{a{-}1\,a\,b\,c}}{\br{b\,c\,d{-}1\,d}\br{a{-}1\,a\,c{-}1\,c}}.
\label{eq:alg_gamma}
\end{equation}
Let $L_\rho^\pm=P_a^\pm\vee Q_c^\pm$ be the two four-mass Schubert transversals meeting all four cut edges $e_{a_r-1}=(Z_{a_r-1}Z_{a_r})$ ($r=0,1,2,3$, exchanged under $\sqrt{\Delta_\rho}\mapsto -\sqrt{\Delta_\rho}$), given explicitly by $P_a^\pm=Z_{a-1}+t_\pm Z_a\in e_{a-1}$ and $Q_c^\pm=Z_{c-1}+s_\pm Z_c\in e_{c-1}$, where $t_\pm$ solve
\begin{equation}
\br{P_a(t)\,c{-}1\,d{-}1\,d}\br{P_a(t)\,c\,b{-}1\,b}
-\br{P_a(t)\,c\,d{-}1\,d}\br{P_a(t)\,c{-}1\,b{-}1\,b}=0,
\qquad
s_\pm=-\frac{\br{P_a^\pm\,c{-}1\,b{-}1\,b}}{\br{P_a^\pm\,c\,b{-}1\,b}},
\label{eq:Lpm_quad}
\end{equation}
whose discriminant equals $\Delta_\rho$ up to a rational square in four-brackets. Each long cyclic gap $g_r=(a_{r+1}-a_r)\bmod n\ge 3$ contributes two additional endpoint letters~\cite{HLZ,Mago:2020kmp,Yang:2022gko},
\begin{equation}
\beta_{\rho,r}^{(1)}=\frac{\br{L_\rho^+\,a_r\,a_r{+}1}\br{L_\rho^-\,a_r\,a_{r+1}{-}1}}{\br{L_\rho^-\,a_r\,a_r{+}1}\br{L_\rho^+\,a_r\,a_{r+1}{-}1}},\qquad
\beta_{\rho,r}^{(2)}=\frac{\br{L_\rho^+\,a_{r+1}{-}2\,a_{r+1}{-}1}\br{L_\rho^-\,a_r\,a_{r+1}{-}1}}{\br{L_\rho^-\,a_{r+1}{-}2\,a_{r+1}{-}1}\br{L_\rho^+\,a_r\,a_{r+1}{-}1}},
\label{eq:alg_gap}
\end{equation}
both collapsing identically to $1$ whenever $g_r=2$ ($a_r{+}1=a_{r+1}{-}1$).

\topic{Counting the letters}
Table~\ref{tab:master_4br} gives the complete, pairwise-disjoint all-multiplicity ($n\ge 8$) Pl\"ucker four-bracket specification of $\cA_{n,{\rm NMHV}}^{(2),{\rm rat}}$, $\cA_{n,{\rm MHV}}^{(3),{\rm rat}}$, and the shared four-mass algebraic letters. Each class is generated from its anchor-$1$ template over the exact integer domain by acting on every vertex label $k$ with $\mathbb{Z}_n$ ($k\mapsto k+s\bmod n$) or $D_n$ ($k\mapsto \pm k+s\bmod n$) modulo overall sign, which preserves boundary edges $e_a$ and adjacent planes $\bar i$. Notably, \textbf{Q2}, \textbf{C1a}, \textbf{Q6}, \textbf{C3}, and \textbf{4M} share the identical $\binom{n-5}{3}$-element simplex $3\le a,\; a{+}2\le b,\; b{+}2\le c\le n{-}1$, explaining why their cardinalities are exact integer multiples of $N_{4\rm m}=\tfrac{n}{4}\binom{n-5}{3}$.

Counting the rational families \textbf{L1} through \textbf{C2} in
homogeneous coordinates gives
\begin{equation}
N_{n,{\rm NMHV}}^{(2),{\rm rat}}=\frac{n(10n^3-177n^2+1058n-2121)}{6},
\label{eq:count}
\end{equation}
in agreement with explicit enumeration through twelve points
(Table~\ref{tab:alphabet}).
In the symbol files, the first four twistors are the standard basis
vectors, $Z_5=(1,1,1,1)$, and the first component of each remaining
twistor is unity. The five minors of $(Z_1,\ldots,Z_5)$ and the
$n-5$ minors $\br{234j}$ with $6\le j\le n$ are then $\pm1$.

There are $N_{4\rm m}=\tfrac n4\binom{n-5}{3}$ four-mass quartets.
Each admits two planar pairings and two choices of which chord
to dualize. The mixed chords (\textbf{Q6}) therefore contribute
$4N_{4\rm m}$ letters. The parity partners \textbf{Q2} and \textbf{C3}
have the same index domain as \textbf{Q6} but also include reflections
(Table~\ref{tab:master_4br}), giving $8N_{4\rm m}$ letters each.
Adding \textbf{C3} and \textbf{Q6} to the NMHV alphabet yields
\begin{align}
N_{n,{\rm MHV}}^{(3),{\rm rat}}
&=N_{n,{\rm NMHV}}^{(2),{\rm rat}}+12N_{4\rm m}\nonumber\\
&=\frac{n(13n^3-231n^2+1379n-2751)}{6}.
\label{eq:mhv3_count}
\end{align}

A box with $m_\rho$ two-particle corners contributes $17-2m_\rho$
independent algebraic letters.
To sum $m_\rho$ over all boxes, we mark a two-particle corner in
$n$ ways and distribute the remaining particles among three corners
of size at least two in $\binom{n-6}{2}$ ways. Hence
\begin{equation}
N_n^{\rm alg}=17N_{4\rm m}-2n\binom{n-6}{2}.
\label{eq:oddcounts}
\end{equation}
Table~\ref{tab:alphabet} counts the letters of the DCI symbols we
bootstrap. For $4\mid n$, we exclude the additional frozen
infinity-twistor letters that enter through $H_n^{\rm min}$ upon
conversion to minimal normalization~\cite{Sklyanin}.

\begin{table}[!htbp]
\centering\footnotesize
\renewcommand{\arraystretch}{1.14}
\caption{Complete all-multiplicity ($n\ge 8$) explicit four-bracket specification of the $k+L=3$ symbol alphabet (homogeneous convention; $N_{4\rm m}=\tfrac{n}{4}\binom{n-5}{3}$). Classes \textbf{L1} through \textbf{C2} form $\cA_{n,{\rm NMHV}}^{(2),{\rm rat}}$; \textbf{Q6} ($\cA_n^{\rm mix}$) and \textbf{C3} ($\cA_n^{\rm par}$) complete $\cA_{n,{\rm MHV}}^{(3),{\rm rat}}$; \textbf{4M} generates all shared algebraic letters via Eqs.~\eqref{eq:alg_basic} and~\eqref{eq:alg_gap} ($17-2m_\rho$ per quartet, where $m_\rho$ counts length-$2$ gaps among $\{a{-}1,b{-}a,c{-}b,n{+}1{-}c\}$). Under the listed group, eleven rows are strictly $1$-to-$1$, while $\mathbb{Z}_n^*$ (\textbf{L1}), $D_n/2$ (\textbf{C1a}, $N_1(e_a)\leftrightarrow N_b(e_c)$), and $\mathbb{Z}_n/4$ (\textbf{4M}, cyclic quartet relabeling) denote distinct shifts, uniform $2$-to-$1$, and uniform $4$-to-$1$ orbits.}
\label{tab:master_4br}
\begin{ruledtabular}
\begin{tabular}{@{}l c l l c c rrrrr@{}}
Class & Deg. & Anchor-$1$ four-bracket generator & Exact index domain & Group & All-$n$ count & $n=8$ & $n=9$ & $n=10$ & $n=11$ & $n=12$ \\
\hline
\textbf{L1}      & 1 & $\br{12ab}$                               & $3\le a<b\le n$                             & $\mathbb{Z}_n^*$ & $\binom{n}{4}-N_{4\rm m}$ &  68 & 117 &  185 &  275 &  390 \\
\textbf{Q1}      & 2 & $\br{1(2\,n)\,e_a e_b}$                   & $3\le a,\; a{+}2\le b\le n{-}2$             & $\mathbb{Z}_n$   & $n\binom{n-5}{2}$         &  24 &  54 &  100 &  165 &  252 \\
\textbf{Q2}      & 2 & $\br{1(2\,n)\,e_a(bc)}$                   & $3\le a,\; a{+}2\le b,\; b{+}2\le c\le n{-}1$ & $D_n$          & $2n\binom{n-5}{3}$        &  16 &  72 &  200 &  440 &  840 \\
\textbf{Q3}      & 2 & $\br{1\,e_a e_b e_c}$                     & $2\le a,\; a{+}2\le b,\; b{+}2\le c\le n{-}1$ & $\mathbb{Z}_n$ & $n\binom{n-4}{3}$         &  32 &  90 &  200 &  385 &  672 \\
\textbf{Q4}      & 2 & $\br{12\,\bar a\cap\bar b}$               & $4\le a,\; a{+}3\le b\le n{-}1$             & $\mathbb{Z}_n$   & $n\binom{n-6}{2}$         &   8 &  27 &   60 &  110 &  180 \\
\textbf{Q5a}     & 2 & $\br{1(23)\,e_a(b\,n)}$                   & $4\le a,\; a{+}2\le b\le n{-}2$             & $D_n$            & $2n\binom{n-6}{2}$        &  16 &  54 &  120 &  220 &  360 \\
\textbf{Q5b$_1$} & 2 & $\br{12\,\bar a\cap(b\,e_c)}$             & $4\le a,\; a{+}2\le b,\; b{+}2\le c\le n{-}1$ & $D_n$          & $2n\binom{n-6}{3}$        &   0 &  18 &   80 &  220 &  480 \\
\textbf{Q5b$_2$} & 2 & $\br{12\,\bar a\cap(e_b\,c)}$             & $4\le a,\; a{+}2\le b,\; b{+}3\le c\le n$   & $D_n$            & $2n\binom{n-6}{3}$        &   0 &  18 &   80 &  220 &  480 \\
\textbf{C1a}     & 3 & $\br{\bar 1\cap(1\,e_a)\cap\bar b\cap(b\,e_c)}$ & $3\le a,\; a{+}2\le b,\; b{+}2\le c\le n{-}1$ & $D_n/2$  & $n\binom{n-5}{3}$         &   8 &  36 &  100 &  220 &  420 \\
\textbf{C1b}     & 3 & $\br{\bar 1\cap(1\,e_a)\cap\bar c\cap(c\,e_b)}$ & $3\le a<b,\; b{+}3\le c\le n{-}1$             & $\mathbb{Z}_n$ & $n\binom{n-5}{3}$   &   8 &  36 &  100 &  220 &  420 \\
\textbf{C2}      & 3 & $\br{\bar 1\,e_a e_b e_c}$                & $3\le a,\; a{+}2\le b,\; b{+}2\le c\le n{-}2$ & $\mathbb{Z}_n$ & $n\binom{n-6}{3}$         &   0 &   9 &   40 &  110 &  240 \\
\hline
\multicolumn{5}{@{}l}{\textbf{Two-loop NMHV rational total} $\cA_{n,{\rm NMHV}}^{(2),{\rm rat}}$} & Eq.~\eqref{eq:count} & \textbf{180} & \textbf{531} & \textbf{1265} & \textbf{2585} & \textbf{4734} \\
\hline
\textbf{Q6}      & 2 & $\br{1a\,\bar b\cap\bar c}$ ($\cA_n^{\rm mix}$) & $3\le a,\; a{+}2\le b,\; b{+}2\le c\le n{-}1$ & $\mathbb{Z}_n$ & $n\binom{n-5}{3}$   &   8 &  36 &  100 &  220 &  420 \\
\textbf{C3}      & 3 & $\br{\bar 1\cap(1\,e_a)\cap\bar b\cap\bar c}$ ($\cA_n^{\rm par}$) & $3\le a,\; a{+}2\le b,\; b{+}2\le c\le n{-}1$ & $D_n$ & $2n\binom{n-5}{3}$ & 16 & 72 & 200 & 440 & 840 \\
\hline
\multicolumn{5}{@{}l}{\textbf{Three-loop MHV rational total} $\cA_{n,{\rm MHV}}^{(3),{\rm rat}}$} & Eq.~\eqref{eq:mhv3_count} & \textbf{204} & \textbf{639} & \textbf{1565} & \textbf{3245} & \textbf{5994} \\
\hline
\textbf{4M}      & alg. & $\rho=(1,a,b,c)$ & $3\le a,\; a{+}2\le b,\; b{+}2\le c\le n{-}1$ & $\mathbb{Z}_n/4$ & Eq.~\eqref{eq:oddcounts} & \textbf{18} & \textbf{99} & \textbf{305} & \textbf{715} & \textbf{1425}
\end{tabular}
\end{ruledtabular}
\end{table}

\section{Bootstrap constraints and the two-particle invariants}
\label{app:constraints}

\topic{Endpoint conditions}
A basis for the $n(n-5)/2$-dimensional first-entry space $W_1$
is given by
$\log u_{ij}$ with
\[
u_{ij}=\frac{x_{i,j+1}^2 x_{i+1,j}^2}{x_{ij}^2 x_{i+1,j+1}^2},
\qquad 3\leq (j-i)\bmod n\leq n-3,
\]
where each unordered pair is counted once.
For three-loop MHV amplitudes, the last entry is a projectively
invariant combination of logarithms of $\br{\bar i\,j}$, as described
in the Letter~\cite{Caron-Huot:2011zgw,Caron-Huot:2011dec,MHV3Octagon}.

\topic{Extended Steinmann relations}
For each prefix length $0\leq r\leq 2L-2$, we write the symbol as
$S=\sum_{|P|=r}P\otimes S_P$ and require
\[
\operatorname{Disc}_J\operatorname{Disc}_I S_P=0
\]
for every prefix $P$ and all $2[\binom{n}{4}-n(n-4)]$ ordered
pairs of overlapping channels. For algebraic
letters we take the two discontinuities on compatible sheets.

For $4\nmid n$ we impose ES directly on the BDS-like symbol.
For $4\mid n$ we impose ES on the minimally normalized symbol
$S=\cS(R_{n,k}^{(L)})+K_{n,k}^{(L)}$, giving
\begin{equation}
\operatorname{Disc}_J\operatorname{Disc}_I
\bigl[\cS(R_{n,k}^{(L)})\bigr]_P
=-\operatorname{Disc}_J\operatorname{Disc}_I
\bigl[K_{n,k}^{(L)}\bigr]_P.
\label{eq:affine}
\end{equation}
The additional infinity-twistor letters enter only through the
known lower-loop shift $K_{n,k}^{(L)}$ (Appendix~\ref{app:normalizations}).

\topic{Collinear limit}
For $4\nmid n$, we first subtract the lower-loop terms in
Eq.~\eqref{eq:norm} to restore BDS normalization. For the
$k$-preserving limit we take
\[
Z_n=Z_{n-1}+\epsilon(Z_{n-2}+\tau Z_1)+\epsilon^2\xi Z_2,
\qquad \epsilon\to0.
\]
After reducing the five-brackets in the NMHV sector, each
surviving coefficient symbol must be independent of $\epsilon$,
$\tau$, and $\xi$ at leading order. Dihedral invariance relates
this channel to every other adjacent channel.

\topic{The weight-six MHV space}
We can account for the dimensions of $\mathcal W_{n,6}$ in
Table~\ref{tab:bootstrap_params} by identifying the products that
accompany the three-loop remainder. Write
$R_L=R_{n,0}^{(L)}$ for $L=2,3$. Products of functions whose symbols
obey both endpoint conditions also obey them, since the first and
last entries of each shuffle come from the corresponding ends of
the factors. Integrability is likewise preserved. We use the
three-loop solution to describe this space after the bootstrap.

At $n=9,10,11$, the one-loop BDS-like MHV amplitude $H_n$ and the
two-loop remainder $R_2$ both obey the endpoint
conditions~\cite{Caron-Huot:2011zgw,Sklyanin}. The three directions are
\begin{equation}
\mathcal W_{n,6}=\operatorname{span}_{\QQ}
\bigl\{\cS(H_n^3),\,\cS(H_nR_2),\,\cS(R_3)\bigr\},
\qquad n=9,10,11.
\label{eq:mhv_basis_H}
\end{equation}
The two products are precisely those entering the change of
normalization in Eq.~\eqref{eq:norm}. All three symbols are
dihedrally invariant.

For $4\mid n$ the BDS-like normalization is unavailable, but
two-particle invariants alone admit nontrivial DCI ratios.
Dual conformal invariance of $\sum_i c_i\log s_i$, with
$s_i=x_{i,i+2}^2$, requires $c_i+c_{i-2}=0$. Cyclicity of the
indices forces all $c_i$ to vanish for $4\nmid n$. For $n=4m$
there are two independent logarithms,
\begin{equation}
h_j=\log\prod_{t=0}^{m-1}\frac{s_{j+4t}}{s_{j+4t+2}},\qquad j=1,2.
\label{eq:frozen}
\end{equation}
Built solely from consecutive four-brackets, they obey both endpoint
conditions and have no multiparticle discontinuities. Let
$V_d=\operatorname{span}_{\QQ}\{h_1^a h_2^{d-a}:0\leq a\leq d\}$.
At twelve points we find
\begin{equation}
\mathcal W_{12,6}
=\cS(V_6)\oplus\cS(R_2 V_2)\oplus\QQ\,\cS(R_3),
\qquad \dim\mathcal W_{12,6}=7+3+1=11.
\label{eq:mhv_basis_h}
\end{equation}

To see independence in Eqs.~\eqref{eq:mhv_basis_H}
and~\eqref{eq:mhv_basis_h}, first project onto words containing
algebraic letters. Only $\cS(R_3)$ contributes. Among the remaining
terms, only the products involving $R_2$ contain irreducible
quadratic letters~\cite{Caron-Huot:2011zgw,Sklyanin}. Projecting onto
words with such a letter commutes with multiplication by the symbols
of $H_n$ or $h_j$, which use only Pl\"ucker letters. The shuffle
algebra has no zero divisors, so multiplication by the projected
symbol of $R_2$ is injective. Together with the independence of
$h_1,h_2$, this establishes the independence of the listed products.
Together with $\cS(R_3)$, these symbols exhaust the dimensions
obtained by sewing at each multiplicity in Table~\ref{tab:bootstrap_params}.

\topic{Dihedral symmetry and homogeneous ES solutions}
A cyclic shift
sends $(h_1,h_2)$ to $(h_2,-h_1)$, and the reflection
$s_i\mapsto s_{2-i}$ flips the sign of $h_2$ alone.
The only quadratic invariant up to scale is $h_1^2+h_2^2$.
The degree-six invariants are spanned by
\begin{equation}
h_1^6+h_2^6,\qquad h_1^4h_2^2+h_1^2h_2^4.
\label{eq:mhv_variations}
\end{equation}
Thus the three summands of Eq.~\eqref{eq:mhv_basis_h} contribute
$2+1+1=4$ dihedral singlets. The inhomogeneous ES equations leave
two free parameters. Since the two polynomials in
Eq.~\eqref{eq:mhv_variations} have no multiparticle discontinuities,
their symbols span the entire homogeneous solution space left by ES.

For any $n=4m$, as $p_1\to zP$ and $p_2\to(1-z)P$, $h_1$
diverges logarithmically while $h_2$ stays finite and acquires a
shift $\log[(1-z)/z]$. The two variations in
Eq.~\eqref{eq:mhv_variations} thus diverge as $h_1^6$ and
$h_1^4h_2^2$, respectively, for generic kinematics. No nonzero
linear combination has a smooth limit. This fixes the last two
parameters at twelve points.

\topic{A lower-loop contribution to the NMHV ambiguity}
Let $P_n=R_{n,1}^{(1)}$ denote the one-loop NMHV ratio function.
At twelve points the same two logarithms give a homogeneous
variation of the two-loop NMHV symbol,
\begin{equation}
\delta\cS_{12}^{\rm NMHV}
=\cS(P_{12})\shuffle\cS(h_1^2+h_2^2).
\label{eq:nmhv_frozen_product}
\end{equation}
The one-loop ratio function obeys Steinmann~\cite{OneLoop} and
has no spurious poles. Shuffling in $h_1,h_2$ preserves ES, since
neither has a multiparticle discontinuity. The logarithms are
regular at generic spurious divisors, so the residues still cancel.
The three products with $h_1^2,h_1h_2,h_2^2$ are independent modulo
the tree subspace because $P_{12}$ is nonzero modulo the tree
amplitude and shuffle multiplication has no zero divisors.
Only the combination in Eq.~\eqref{eq:nmhv_frozen_product} is
dihedrally invariant up to scale. It accounts for one of the three
directions in Table~\ref{tab:bootstrap_params} before collinear
smoothness is imposed.

For $n=9,10,11$ the analogous product $P_n H_n$ violates ES.
Let $D_{ij}$ extract the discontinuity in $x_{ij}^2$ at symbol
level. Since the two factors separately obey Steinmann, only
cross terms contribute in the overlapping channels $(1,4)$ and $(2,5)$,
\begin{equation}
D_{25}D_{14}\cS(P_n H_n)
=D_{14}\cS(P_n)\shuffle D_{25}\cS(H_n)
+D_{25}\cS(P_n)\shuffle D_{14}\cS(H_n).
\label{eq:nmhv_cross_terms}
\end{equation}
Set $q=\br{1(2n)(34)(56)}$. From Eqs.~(3.6) and (A.2)--(A.4)
of Ref.~\cite{OneLoop}, the coefficient of $q$ in $D_{14}\cS(P_n)$
is a nonzero multiple of $[13456]$ modulo the tree amplitude,
whereas $D_{25}\cS(P_n)$ contains no $q$.
The symbol of $H_n$ uses only Pl\"ucker letters, and
$D_{25}\cS(H_n)$ contains $\br{1235}$ by Eq.~(4.2) of Ref.~\cite{Sklyanin}.
Thus the first term in Eq.~\eqref{eq:nmhv_cross_terms} contributes
to $q\otimes\br{1235}$ with no cancellation from the second.

\section{Adjacency tests for the two-loop NMHV symbols}
\label{app:adjacency}

As for ES, we use BDS-like normalization for $4\nmid n$ and
minimal normalization for $4\mid n$.
For rational letters $\phi_1,\phi_2$ in homogeneous Pl\"ucker
coordinates we use the Sklyanin-bracket
criterion~\cite{Drummond:2017ssj,Sklyanin},
\begin{equation}
\{\log\phi_1,\log\phi_2\}_{\rm Sk}\in\tfrac12\mathbb Z.
\label{eq:sklyanin}
\end{equation}
Following Ref.~\cite{Sklyanin}, we treat the extra infinity-twistor
letters in minimal normalization as frozen variables adjacent to
every letter.

\emph{Adjacent symbol letters.} Among consecutive rational letters,
precisely $N_{4\rm m}$ distinct unordered pairs fail
Eq.~\eqref{eq:sklyanin}, one for each four-mass box. They occur
only in entries two and three and correspond to the two crossing
channels of the box. For example, the coefficient of $[1245n]$
contains the word
\[
\tfrac12\,\br{123n}\otimes\br{2367}\otimes\br{145n}\otimes\br{125n}.
\]
The middle two four-brackets violate weak separation and correspond
to the crossing channels $x_{37}^2$ and $x_{15}^2$. In the full
symbol, the algebraic terms with prefix~\eqref{eq:boxprefix} cancel
the corresponding double discontinuities of the rational part, as
required by ES~\cite{AllLoop}.

\emph{Final entries and $R$-invariants.} We next test adjacency
between each final letter $\phi$ and the five poles of its
accompanying $R$-invariant~\cite{Drummond:2009fd,Drummond:2018dfd,Mago:2019waa,OneLoop,Hsu:2026NMHV}.
Let $\mathcal Y_\phi$ be the span of all five-brackets whose five
poles are each adjacent to $\phi$ by the criterion above. Writing
$P$ for a three-letter prefix, we find that the full symbol admits
the representation
\begin{equation}
S=\sum_{P,\phi} C_{P,\phi}\,P\otimes\phi,\qquad
C_{P,\phi}\in\mathcal Y_\phi.
\label{eq:final_adjacency}
\end{equation}
Allowing all $\binom n5$ five-brackets modulo six-term identities
resolves every apparent violation in a fixed basis, including
those for prefixes with algebraic letters.

\topic{Obstructions in BDS normalization}
We call a homogeneous final letter $\phi$ \emph{obstructed} if
$C_{P,\phi}\notin\mathcal Y_\phi$ for at least one prefix $P$.
This counts each letter once, independently of the choice of
five-bracket basis. For $S=\cS(R_{n,1}^{(2)})$ we find
$36,50,66,84$ obstructed letters at $n=9,10,11,12$, respectively.
At each multiplicity they are exactly the nonfrozen four-brackets
$\br{\bar i\,j}$. We conjecture that for all $n\ge9$ the set is
\begin{equation}
 \mathcal O_n^{\rm BDS}
 =\bigl\{\br{\bar i\,j}:1\le i,j\le n,\quad
 j-i\not\equiv 0,\pm1,\pm2\pmod n\bigr\},
 \qquad N_{\rm obs}^{\rm BDS}=|\mathcal O_n^{\rm BDS}|=n(n-5).
 \label{eq:bds_obstructions}
\end{equation}
For fixed $i$, the choices $j=i,i\pm1$ give vanishing brackets
and $j=i\pm2$ give frozen ones. Each remaining bracket contains a
unique consecutive triple, so the $n-5$ choices for each $i$ give
distinct letters.

The obstruction set is empty for $\cS(E_{n,1}^{(2)})$ at
$n=9,10,11$ and for $\cS(E_{12,1}^{(2),{\rm min}})$ at $n=12$.
The NMHV shift in Eq.~\eqref{eq:norm} and $K_{12,1}^{(2)}$ involve
only rational one-loop letters. They leave all coefficients with
algebraic prefixes unchanged.

\section{Two-dimensional kinematics}
\label{app:limits}

At $n=10,12$ we restrict our four-dimensional symbols to
$\mathbb R^{1,1}$. We use BDS normalization for comparison with
Refs.~\cite{Caron-Huot:2013vda,He:ReducedOctagons}, subtracting
the lower-loop terms in Eq.~\eqref{eq:norm} at ten points.
In all four cases the singular terms cancel and two different
paths to the limit give identical symbols.

The odd and even twistors lie on separate projective
lines~\cite{Alday:2009yn,Heslop:2010kq}. Each four-mass box
$\rho=(a,b,c,d)$ selects four points on each line, with cross-ratios
$z_\rho$ and $\bar z_\rho$. Of the five letters in the $A_2$
alphabet~\cite{He:ReducedOctagons},
\[
 \{z_\rho,\,1-z_\rho,\,\bar z_\rho,\,1-\bar z_\rho,\,z_\rho-\bar z_\rho\},
\]
only $z_\rho-\bar z_\rho$ depends on both lines. We find $25$
such mixed letters at ten points and $105$ at twelve points.
In both amplitudes each mixed letter occurs only in the third
entry, immediately after the box prefix $B_\rho$ of
Eq.~\eqref{eq:boxprefix}.

\topic{The reduced symbols}
Let $\cS_\parallel$ denote the terms with no mixed letter.
To obtain them, factor each entry in the limit and drop the
powers of $z_\rho-\bar z_\rho$ for every box. For example,
$z_\rho(z_\rho-\bar z_\rho)/\bar z_\rho$ contributes
$z_\rho/\bar z_\rho$ to that entry. Restoring the mixed letters
gives, for $n=10,12$,
\begin{align}
 \left.\cS(R_{n,1}^{(2)})\right|_{\mathbb R^{1,1}}
 &=\cS_\parallel(R_{n,1}^{(2)})
 +\sum_\rho(-1)^{a+b+c+d}G_\rho\,
 B_\rho\otimes(z_\rho-\bar z_\rho)\otimes(X/Y),\nonumber\\
 \left.\cS(R_{n,0}^{(3)})\right|_{\mathbb R^{1,1}}
 &=\cS_\parallel(R_{n,0}^{(3)})
 +\sum_\rho(-1)^{a+b+c+d}
 B_\rho\otimes(z_\rho-\bar z_\rho)\otimes\mathcal T_\rho .
 \label{eq:2dresults}
\end{align}
Here $X=z_\rho/\bar z_\rho$ and $Y=(1-z_\rho)/(1-\bar z_\rho)$
are the two ratios already present in $B_\rho$. The MHV tail is
\begin{equation}
 \mathcal T_\rho=
 (Y\otimes u_\rho-X\otimes v_\rho)\otimes(u_\rho v_\rho)
 +(X\otimes X-Y\otimes Y)\otimes(XY)
 +3\,(X/Y)^{\otimes3}.
 \label{eq:2dtail}
\end{equation}
Here $A^{\otimes m}$ denotes $m$ consecutive copies of $A$.
Thus~$(X/Y)^{\otimes 3}=(X/Y)\otimes(X/Y)\otimes(X/Y)$.

We sum once over each box with $a<b<c<d$. For three points on either line, we define the
three-bracket~\cite{Caron-Huot:2013vda}
\[
 [ijk]=\frac{\delta^{0|2}\!\bigl((ij)\eta_k+(jk)\eta_i+(ki)\eta_j\bigr)}
                  {(ij)(jk)(ki)}.
\]
Here $(ij)$ is the $2\times 2$ determinant of the homogeneous
coordinates of points $i$ and $j$, and $\eta_i$ has two Grassmann
components. We use square brackets on both lines. To form the NMHV
prefactor $G_\rho$, omit each of the four cut edges in turn and
sum the products of the three-brackets of the remaining odd
and even endpoints. For example,
\[
 G_{(2,4,6,8)}=[135][246]+[137][248]+[157][268]+[357][468].
\]

\end{document}